\documentclass[10pt,twocolumn,a4paper]{article}

\usepackage[utf8]{inputenc}
\usepackage[
    a4paper,
    top=1.8cm,
    bottom=1.9cm,
    left=1.7cm,
    right=1.7cm,
    columnsep=0.6cm
]{geometry}

\usepackage{microtype}
\usepackage{amsmath,amssymb}
\usepackage{graphicx}
\usepackage{booktabs}
\usepackage{xcolor}
\usepackage{url}
\usepackage{balance}
\usepackage{stfloats}
\usepackage[
    colorlinks=true,
    linkcolor=blue!55!black,
    citecolor=blue!55!black,
    urlcolor=blue!55!black
]{hyperref}
\usepackage[
    font=small,
    labelfont=bf,
    labelsep=period
]{caption}
\usepackage[numbers,sort&compress]{natbib}
\makeatletter
\renewcommand\section{\@startsection {section}{1}{\z@}%
    {-2.2ex \@plus -0.6ex \@minus -.2ex}%
    {1.0ex \@plus .2ex}%
    {\normalfont\large\bfseries}}
\renewcommand\subsection{\@startsection{subsection}{2}{\z@}%
    {-1.8ex \@plus -0.5ex \@minus -.2ex}%
    {0.7ex \@plus .2ex}%
    {\normalfont\normalsize\bfseries}}
\makeatother

\hypersetup{
    pdftitle={Exploring Hardware Support for Ternary LLMs in CPUs},
    pdfauthor={David Aledo, Sergio Martínez-Arribas, Pablo Prieto, Pablo Abad, Valentín Puente}
}

\begin{document}

\twocolumn[{%
\begin{@twocolumnfalse}
\begin{center}
    \rule{\linewidth}{0.8pt}\par\vspace{0.55em}
    {\LARGE\bfseries Exploring Hardware Support for Ternary LLMs in CPUs\par}
    \vspace{0.55em}
    \rule{\linewidth}{0.4pt}\par\vspace{1.0em}

    {\normalsize
        David Aledo\textsuperscript{1,*},
        Sergio Mart{\'i}nez-Arribas\textsuperscript{1},
        Pablo Prieto\textsuperscript{1},
        Pablo Abad\textsuperscript{1}, and
        Valent{\'i}n Puente\textsuperscript{1}\par
    }
    \vspace{0.4em}
    {\small\itshape
        \textsuperscript{1}Computer Engineering Group, Department of Inform{\'a}tica y Electr{\'o}nica,\\
        Facultad de Ciencias, Universidad de Cantabria, Spain\\
        \textsuperscript{*}Corresponding author: \href{mailto:aledod@unican.es}{\texttt{aledod@unican.es}}\par
    }
\end{center}

\vspace{0.5em}
\begin{center}
    \begin{minipage}{0.94\linewidth}
        \small
        \noindent\textbf{Abstract.}\quad
        Large Language Models (LLMs) are becoming increasingly ubiquitous. However, their continuously growing number of parameters imposes severe demands on memory capacity and bandwidth. One of the most effective techniques to reduce this footprint is weight quantization, with ternary models representing one of the most aggressive approaches. Ternary models use weights in the set of values $\{-1, 0, 1\}$ (equivalent to about 1.58 bits per weight). While most hardware proposals target standalone FPGA or ASIC accelerators, current general-purpose processors natively support instructions that can accelerate these kinds of workloads. However, most accelerator proposals work with values down to only 8 bits, forcing software inference engines to unpack quantized weights before computation. In this work, we evaluate the implementation of a lightweight, dedicated functional unit (FU) in an open-source, in-order RISC-V processor (Rocket) that can natively execute single-cycle SIMD dot products on packed ternary weights via a custom instruction. Our implementation spans the full stack from Chisel RTL to the \texttt{bitnet.cpp}/\texttt{llama.cpp} inference framework. At the kernel level (\texttt{ggml\_vec\_dot\_i2\_i8\_s}), FPGA prototyping via Chipyard achieves a $10.58\times$ speedup over a scalar baseline with only a $1.25\%$ LUT increase (single-core Rocket). This speedup exceeds those of three configurations of the Saturn RISC-V vector unit ($1.83\times$--$3.34\times$ speedup at $2.36\times$--$3.59\times$ tile LUT utilization). When running \texttt{llama-cli} on Debian Linux, our FU achieves a $3.24\times$ single-thread speedup ($2.70\times$ with four threads) on a 1B parameter model. Function-level profiling confirms that the FU reduces quantized dot-product execution time to $5\%$ (on a 350M model), shifting the remaining bottleneck to unquantized FP16 layers, suggesting potential for further gains on larger models.
    \end{minipage}
\end{center}
\vspace{1.2em}
\end{@twocolumnfalse}%
}]


\section{Introduction}

Large Language Models (LLMs) have transformed the way we interact with technology. They power applications ranging from virtual assistants to complex agents that can contribute to scientific advancement. Commercial state-of-the-art LLMs contain hundreds of billions of parameters, and this figure continues to increase as we strive for stronger reasoning and generative capabilities. Such parameter counts impose enormous memory capacity requirements on computing systems. Moreover, autoregressive LLM inference is predominantly memory-bound on GPUs and hardware accelerators, meaning moving large amounts of weight data rather than performing calculations is the main performance bottleneck.

To build leaner models suitable for resource-constrained or privacy-sensitive offline deployments, practitioners rely on compression techniques such as pruning, quantization, low-rank factorization, and knowledge distillation, all while striving to preserve model accuracy. Among these techniques, weight quantization is one of the most effective. It converts 32-bit floating-point parameters into lower-precision representations of 8~bits or fewer. BitNet~b1.58~\cite{bitnet_b158} pushes quantization close to the 1-bit limit by introducing ternary LLMs, in which every weight takes values strictly from $\{-1, 0, 1\}$ (requiring 1.58~bits of information per weight in its optimal representation). This model achieves perplexity and downstream task accuracy comparable to full-precision models.

The rapid evolution of LLMs creates a challenging environment for hardware design, which often falls behind algorithmic advancements. Due to their flexibility, low cost, and ubiquity, general-purpose CPUs remain as attractive candidates for edge and local inference, especially for Small Language Models (SLMs). However, mainstream general-purpose processors lack native support for sub-byte arithmetic, the smallest integer width they support is usually 8~bits, which is still much wider than ternary representations. Consequently, CPU inference requires significant software overhead to unpack and dequantize ternary weights into wider integer types before performing the arithmetic operations. Recent CPU frameworks such as \texttt{bitnet.cpp}~\cite{bitnet}, mitigate this overhead through table-lookup kernels (TL1 and TL2). However, these kernels depend on wide SIMD shuffle and lookup instructions, which are only available in high-end processors (e.g., x86 AVX or advanced ARM extensions). Meanwhile, most dedicated hardware proposals focus on accelerators rather than lightweight processor extensions.

\begin{figure*}[!t]
    \centering
    \includegraphics[width=0.85\linewidth]{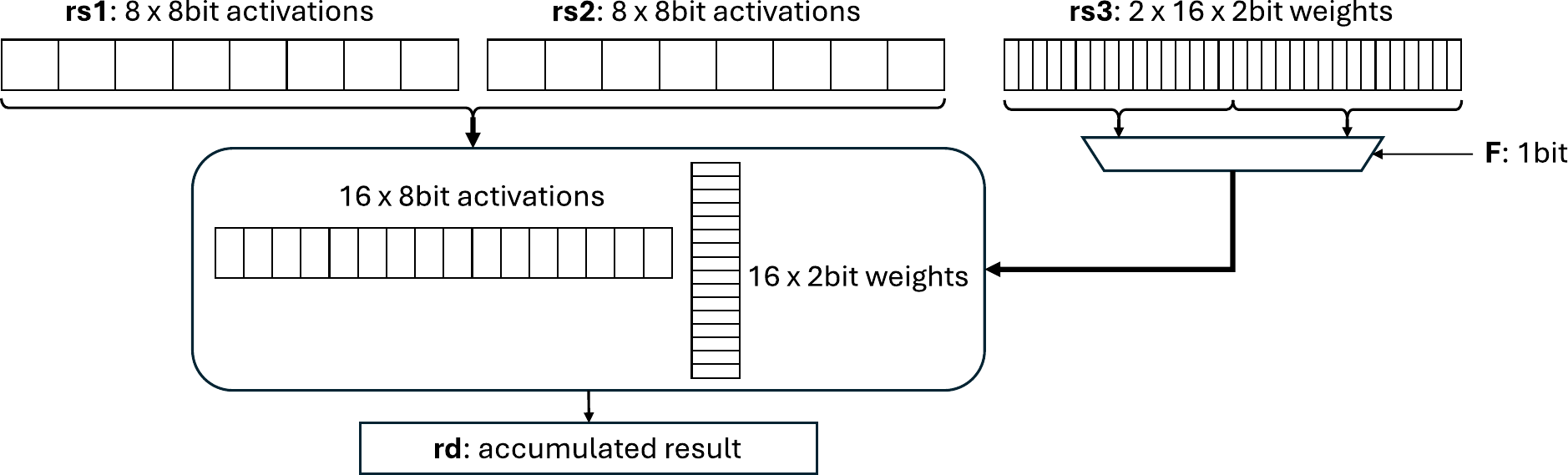}
    \caption{Conceptual block diagram of the proposed Functional Unit.}
    \label{fig:FU}
\end{figure*}

In this work, we examine the trade-offs between performance and area when integrating a compact, dedicated Functional Unit (FU) directly into a general-purpose, in-order processor for processing packed ternary weights natively. We propose a simple, inexpensive hardware mechanism that can be scaled from small microcontrollers to larger general-purpose cores. Our work spans the full hardware-software stack:
\begin{itemize}
    \item \textbf{RTL and ISA integration:} We implement a single-cycle ternary SIMD FU in Chisel~\cite{chisel}, integrate it into the open-source in-order RISC-V Rocket processor~\cite{rocket} via a custom R4-type instruction (including the required third register read port, bypass, and hazard-detection extensions), and expose it to C/C++ inference code via an inline-assembly macro.
    \item \textbf{Kernel comparison against a vector unit:} Using Chipyard~\cite{chipyard} on an FPGA prototype, we compare the core quantized dot-product kernel (\texttt{ggml\_vec\_dot\_i2\_i8\_s}) across a scalar baseline, three configurations of the Saturn RISC-V vector unit~\cite{saturn}, and our ternary packed FU in both cycle speedup and LUT utilization.
    \item \textbf{Full-application evaluation and profiling:} We deploy Linux-capable Rocket FPGA prototypes via \texttt{vivado-risc-v}~\cite{tarassov} to evaluate end-to-end \texttt{llama-cli} inference (\texttt{bitnet.cpp}/\texttt{llama.cpp}~\cite{bitnet,llamacpp}) on synthetic BitNet models from 125M to 1B parameters across 1--4 threads. We also provide function-level execution profiling to support the results on scaling behavior.
\end{itemize}

\section{Dedicated Functional Unit and Processor Integration}

\subsection{Ternary SIMD Functional Unit}

The proposed Functional Unit (FU) follows the trend of the ongoing development of the packed extension of the RISC-V ISA. It performs a Single Instruction, Multiple Data (SIMD) dot product operation on 8-bit integer input packed activations and 2-bit packed ternary weights. This operation uses three 64-bit source registers (\texttt{rs1}, \texttt{rs2}, and \texttt{rs3}):
\begin{itemize}
    \item \textbf{Input activations (\texttt{rs1} and \texttt{rs2}):} Two 64-bit registers hold $2 \times (64/8) = 16$ signed 8-bit integer (\texttt{int8}) activations.
    \item \textbf{Packed ternary weights (\texttt{rs3}):} One 64-bit register holds $64/2 = 32$ ternary weights, each encoded with 2~bits. Since only 16 activations can be supplied per instruction, a dedicated bit in the instruction encoding selects which set of 16 weights from \texttt{rs3} is consumed, the lower or upper.
\end{itemize}

The FU computes the weighted sum (dot product) of the 16 activations operated by their corresponding ternary weights. The FU then writes the accumulated result to the destination register \texttt{rd} (see Fig.~\ref{fig:FU}). Since the weights are restricted to $\{-1, 0, 1\}$, no hardware multipliers are necessary.
Consequently, the entire 16-element dot product is completed in a single clock cycle, using minimal combinational logic and zero DSP blocks. Crucially, the FU operates directly on the 2-bit packed representation in \texttt{rs3}, completely eliminating the software unpacking instructions required by scalar and standard 8-bit vector implementations.

\subsection{Rocket Core Integration and Software Support}

We developed the FU at the Register-Transfer Level (RTL) in Chisel~\cite{chisel} and integrated it into Rocket~\cite{rocket}, an open-source, configurable, in-order, 64-bit RISC-V processor written in Chisel.

To invoke the FU without conflicting with standard ISA extensions, we mapped the operation to the RISC-V \texttt{custom-0} opcode using an R4-type instruction format (\texttt{rs1}, \texttt{rs2}, \texttt{rs3}, and \texttt{rd}). The least significant bit (LSB) of the 3-bit \texttt{funct3} (\texttt{f3}) field selects between the lower and upper 16 packed weights in \texttt{rs3}, while the two most significant bits of \texttt{f3} are fixed to zero.

Integrating a three-source-operand instruction into the Rocket integer pipeline requires two targeted microarchitectural modifications:
\begin{enumerate}
    \item \textbf{Decode and execution control:} We register the custom opcode in Rocket's instruction decoder and add a dedicated 1-bit control signal that is asserted exclusively for this instruction. This signal routes operands and output selection to our Functional Unit, which operates alongside the standard integer ALU.
    \item \textbf{Third source register support:} Since Rocket's baseline integer pipeline only reads at most two source registers per instruction (\texttt{rs1} and \texttt{rs2}), we add a third read port (\texttt{rs3}) in the register-read stage. We also extend both the hazard-detection unit and the data-forwarding (bypass) network to handle dependencies on \texttt{rs3}.
\end{enumerate}

To avoid modifying the C/C++ compiler toolchain, we expose the custom instruction as an intrinsic implemented with a C preprocessor macro. The macro expands to an inline assembly statement (\texttt{asm}) that encodes the instruction using the RISC-V \texttt{custom-0} opcode. This makes it straightforward to integrate the new intrisinc into the kernels of \texttt{bitnet.cpp}~\cite{bitnet} and \texttt{llama.cpp}~\cite{llamacpp} both of which already use intrinsics.


\section{Experimental Evaluation}

We evaluate our design at two levels: (i)~a microarchitectural comparison of the quantized dot-product kernel against a RISC-V vector unit using Chipyard, and (ii)~a full-system evaluation of end-to-end \texttt{llama-cli} inference running under Debian Linux on FPGA prototypes built with \texttt{vivado-risc-v}.

\subsection{Quantized Dot-Product Kernel Evaluation}

\subsubsection{Methodology and Setup}
To compare our specialized FU against a general-purpose RISC-V vector unit, we benchmarked the BitNet quantized dot-product kernel (\texttt{ggml\_vec\_dot\_i2\_i8\_s}) used in \texttt{llama.cpp}~\cite{bitnet,llamacpp}. We instrumented an execution of \texttt{llama-cli} on a host machine to record the exact input vectors and expected output of a representative call to \texttt{ggml\_vec\_dot\_i2\_i8\_s}. 

These captured inputs are replayed across all evaluated RISC-V designs. The computed outputs are then checked against the host's "golden" output to guarantee functional correctness.

Since the \texttt{bitnet.cpp} library only provides optimized kernels only for x86 (AVX) and ARM vector extensions, we implemented a clean, scalar RISC-V reference version as our baseline, as well as a vectorized implementation targeting the Saturn RISC-V vector unit~\cite{saturn}. All implementations except our ternary packed FU must unpack the 2-bit weights into \texttt{int8} values before executing multiply-accumulate operations.

We generate all kernel prototypes with Chipyard~\cite{chipyard} and deployed them on a Digilent Nexys Video FPGA board. We evaluated five configurations: (i)~the scalar Rocket baseline, (ii)~three Saturn vector unit configurations fitting on the Nexys Video (\texttt{VLEN=64, DLEN=64}; \texttt{VLEN=128, DLEN=64}; and \texttt{VLEN=256, DLEN=128}) and (iii)~Rocket augmented with our ternary packed FU.

Although Chipyard simplifies the integration of Saturn into an FPGA prototype, its FPGA shell workflow does not directly provide a native Linux environment suitable for benchmarking the full \texttt{llama-cli} application. Therefore, Chipyard was used exclusively for isolated kernel benchmarking and tile area comparisons, while full-application experiments were conducted in Section~\ref{sec:full_app}.

\begin{figure}[t]
    \centering
    \includegraphics[width=1.0\linewidth]{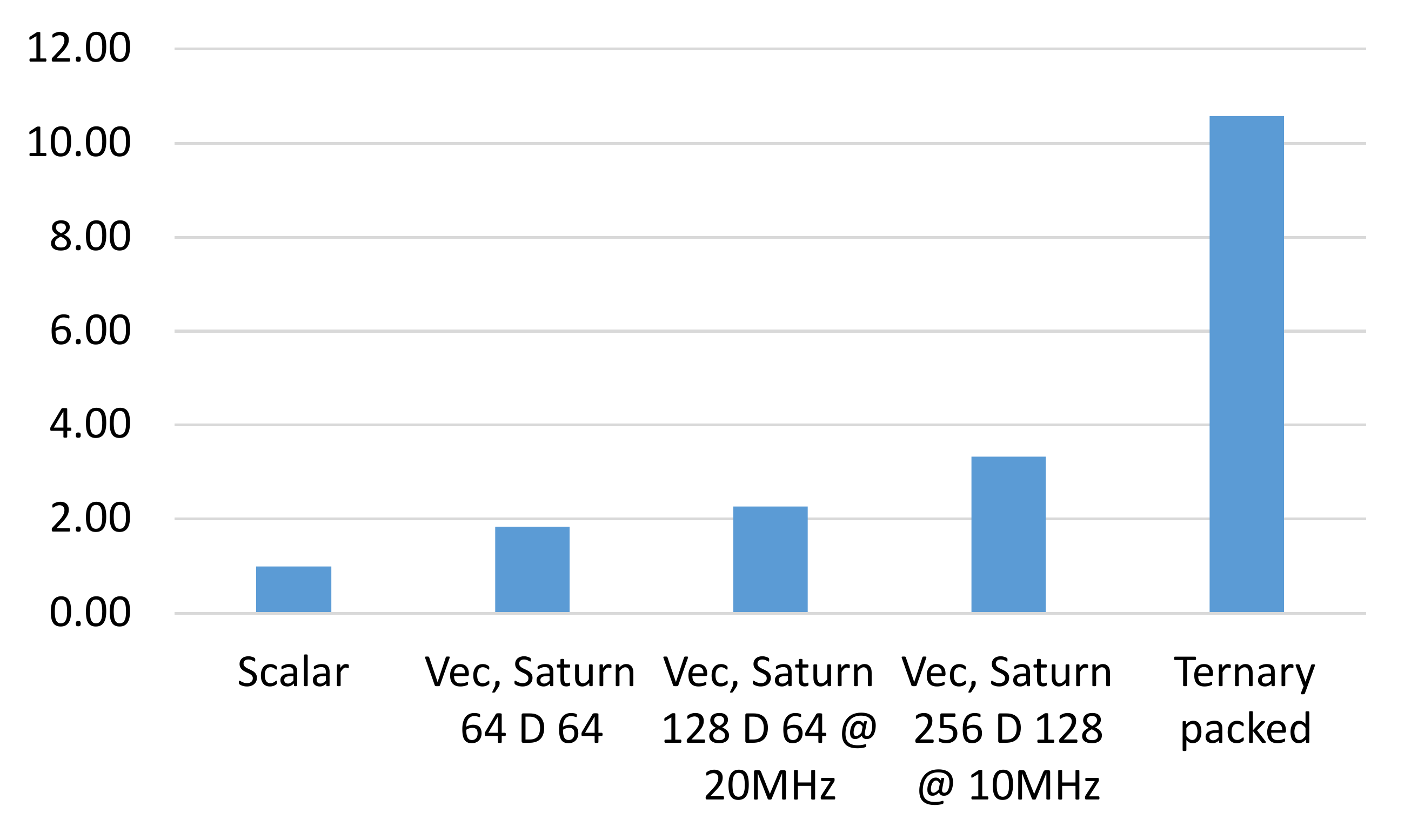}
    \caption{Cycle-count speedup of the \texttt{ggml\_vec\_dot\_i2\_i8\_s} kernel on Chipyard (Nexys Video), normalized to the scalar Rocket implementation. Saturn labels denote \texttt{VLEN} and \texttt{DLEN} (in bits); reduced clock frequencies required for FPGA timing closure are indicated.}
    \label{fig:kernel_speedup}
\end{figure}

The scalar baseline, \texttt{Saturn 64 D 64}, and the ternary packed FU designs all operate at 25~MHz on the Nexys Video. To meet FPGA timing closure, the larger Saturn configurations had to be clocked at 20~MHz (\texttt{VLEN=128, DLEN=64}) and 10~MHz (\texttt{VLEN=256, DLEN=128}). Since in an ASIC or a larger FPGA, the system clock frequency could be constrained by other system components rather than the vector unit, Fig.~\ref{fig:kernel_speedup} reports \emph{cycle-count speedup} relative to the scalar implementation (independent of clock frequency).

\begin{figure}[t]
    \centering
    \includegraphics[width=1.0\linewidth]{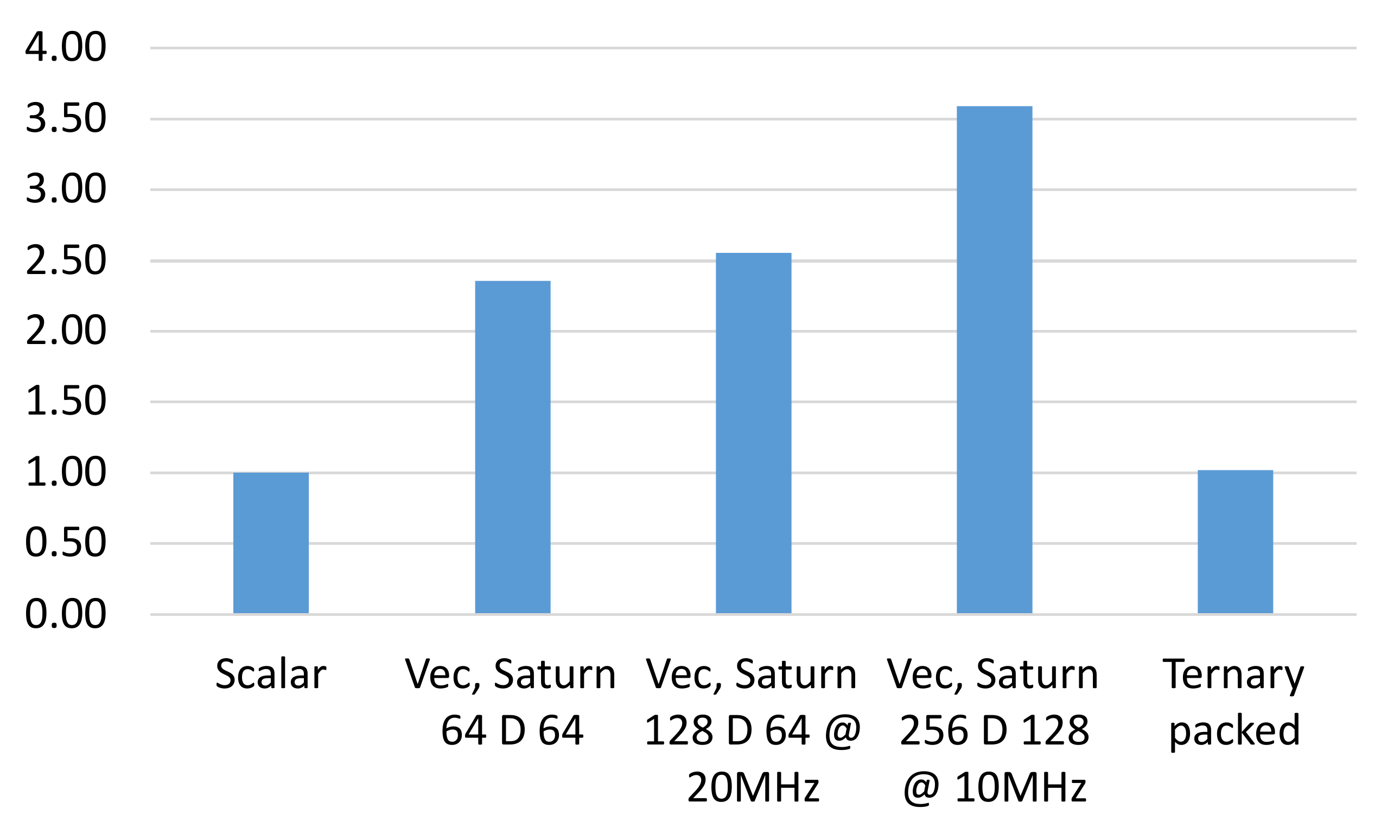}
    \caption{Single \texttt{RocketTile} LUT utilization on Chipyard (Nexys Video), normalized to the baseline scalar Rocket without Saturn or our FU.}
    \label{fig:norm_LUT}
\end{figure}

\subsubsection{Kernel Speedup and Tile Area Results}
Fig.~\ref{fig:kernel_speedup} compares the kernel cycle speedups across all five designs. Saturn's vector configurations achieve speedups of $1.83\times$ (\texttt{VLEN=64, DLEN=64}), $2.26\times$ (\texttt{VLEN=128, DLEN=64}), and $3.34\times$ (\texttt{VLEN=256, DLEN=128}) over the scalar baseline. Despite its wide vector datapaths, Saturn is still limited by the software overhead of unpacking 2-bit ternary weights into 8-bit integer vector registers before arithmetic execution. In contrast, by operating natively on 16 packed ternary weights per instruction in a single cycle, our ternary packed FU achieves a $10.58\times$ cycle speedup---$3.17\times$ faster than the largest evaluated Saturn configuration. Note that, if wall-clock execution time on the Nexys Video were considered, the reduced clock frequencies of the larger Saturn designs would further widen the advantage.

Fig.~\ref{fig:norm_LUT} shows the FPGA LUT utilization of a single \texttt{RocketTile}, normalized to the baseline scalar Rocket tile. Adding the Saturn vector unit dramatically increases tile LUT usage to $2.36\times$ (\texttt{64 D 64}), $2.56\times$ (\texttt{128 D 64}), and $3.59\times$ (\texttt{256 D 128}) relative to the scalar baseline. 

By contrast, our ternary packed FU adds negligible area ($\approx 1.01\times$--$1.02\times$ normalized LUTs). Overall, the specialized FU delivers over $3\times$ higher kernel performance than the largest Saturn vector unit with less than one-third of its LUT footprint.

\subsection{Full-Application Evaluation}
\label{sec:full_app}
The results presented so far are for the kernel \texttt{ggml\_vec\_dot\_i2\_i8\_s}, which represents most of the BitNet model inference time. However, this does not represent the full application performance.
\subsubsection{System Setup and Hardware Utilization}
To validate the correctness of the entire system, measure the end-to-end LLM inference performance, and quantify the resource costs at the SoC-level, we deployed the Rocket processor using Eugene Tarassov's open-source \texttt{vivado-risc-v} framework~\cite{tarassov}. This framework synthesizes the Rocket SoC along with peripherals and prepares a complete Debian Linux kernel and root filesystem to boot natively on FPGA development boards.

Table~\ref{tab:hwutilization} summarizes the FPGA hardware resources consumed by the single-core Rocket configuration (\texttt{rocket64b1} from \texttt{vivado-risc-v}, synthesized on the Nexys Video board) with and without our FU. Adding the FU increases LUT utilization by only $1.25\%$ (625~LUTs) and flip-flops (FFs) by $0.22\%$ (68~FFs), while consuming zero additional BRAMs or DSPs. Note that this modest overhead accounts for not only the arithmetic datapath of the FU itself, but also the auxiliary pipeline logic required to support the third register read port, hazard detection, and operand bypassing.

\begin{table}[t]
    \caption{FPGA hardware resource utilization of the single-core Rocket SoC (\texttt{rocket64b1}, Nexys Video via \texttt{vivado-risc-v}) without and with our FU.}
    \centering
    \footnotesize
    \setlength{\tabcolsep}{5pt}
    \begin{tabular}{l r r r}
        \toprule
        \textbf{Resource} & \textbf{Without FU} & \textbf{With FU} & \textbf{Increment} \\
        \midrule
        LUTs & 50,188 & 50,813 & $+1.25\%$ \\
        FFs  & 31,608 & 31,676 & $+0.22\%$ \\
        BRAM & 27     & 27     & $0\%$     \\
        DSPs & 15     & 15     & $0\%$     \\
        \bottomrule
    \end{tabular}
    \label{tab:hwutilization}
\end{table}

\subsubsection{Benchmark Models and Execution Profiling}
We generated synthetic BitNet \texttt{I2\_S} models from 50M to 1B parameters using the model-generation script provided with \texttt{bitnet.cpp}~\cite{bitnet}. Each model uses authentic BitNet layer dimensions, with weights that are randomly reordered and truncated from larger pre-trained models. Because dense matrix-vector dot products exhibit data-independent control flow and latency, the synthetic weights faithfully reflect the real inference execution performance. All end-to-end \texttt{llama-cli} runs execute with the same prompt generating 50~tokens to get the measure.

To understand how execution time is distributed across kernels as the model size scales, Table~\ref{tab:flamegraphs_host} presents the execution time breakdown of \texttt{llama-cli} profiled on a host CPU across model sizes ranging from 50M to 1B parameters. Two dot-product kernels account for over $96\%$ of total runtime: \texttt{vec\_dot\_i2\_i8\_s} (quantized ternary linear layers) and \texttt{vec\_dot\_f16} (unquantized half-precision layers such as token embeddings and the output head). 

Since unquantized layers do not scale proportionally with quantized feed-forward and projection layers, the share of \texttt{vec\_dot\_i2\_i8\_s} rises monotonically from $72.51\%$ at 50M to $95.09\%$ at 1B, while \texttt{vec\_dot\_f16} drops from $24.17\%$ to $2.30\%$.

\begin{table}[t]
    \caption{Execution-time breakdown (\%) of \texttt{llama-cli} profiled on a host CPU across BitNet model sizes.}
    \centering
    \footnotesize
    \setlength{\tabcolsep}{5pt}
    \begin{tabular}{r r r r}
        \toprule
        \textbf{Size} & \textbf{\texttt{vec\_dot\_f16}} & \textbf{\texttt{vec\_dot\_i2\_i8\_s}} & \textbf{Other} \\
        \midrule
        50M  & 24.17 & 72.51 & 3.32 \\
        75M  & 16.79 & 80.17 & 3.04 \\
        125M & 13.22 & 83.89 & 2.89 \\
        200M &  8.19 & 89.07 & 2.74 \\
        350M &  5.22 & 92.13 & 2.65 \\
        700M &  3.04 & 94.35 & 2.61 \\
        1B   &  2.30 & 95.09 & 2.61 \\
        \bottomrule
    \end{tabular}
    \label{tab:flamegraphs_host}
\end{table}

\begin{table*}[t]
    \caption{Execution-time breakdown (\%) of \texttt{llama-cli} comparing host profiling against the Rocket FPGA prototype (Nexys Video via \texttt{vivado-risc-v}) without and with our FU for 75M and 350M models (\texttt{vec\_dot\_f16} and \texttt{vec\_dot\_i2\_i8\_s} abbreviated as \texttt{f16} and \texttt{i2\_i8\_s}).}
    \centering
    \small
    \begin{tabular}{r r r r r r r r r r}
        \toprule
        & \multicolumn{3}{c}{\textbf{Host}} & \multicolumn{3}{c}{\textbf{Rocket (Scalar)}} & \multicolumn{3}{c}{\textbf{Rocket + FU}} \\
        \cmidrule(lr){2-4} \cmidrule(lr){5-7} \cmidrule(lr){8-10}
        \textbf{Size} & \texttt{f16} & \texttt{i2\_i8\_s} & Other & \texttt{f16} & \texttt{i2\_i8\_s} & Other & \texttt{f16} & \texttt{i2\_i8\_s} & Other \\
        \midrule
        75M  & 16.79 & 80.17 & 3.04 & 78.03 & 20.63 & 1.34 & 96.86 & 1.25 & 1.89 \\
        350M &  5.22 & 92.13 & 2.65 & 41.71 & 55.47 & 2.82 & 91.15 & 4.40 & 4.45 \\
        \bottomrule
    \end{tabular}
    \label{tab:flamegraphs_rocket}
\end{table*}

Table~\ref{tab:flamegraphs_rocket} directly compares the breakdown of these values between the host machine and the actual Rocket FPGA prototype (Nexys Video via \texttt{vivado-risc-v}), both with or without our FU, for the 75M and 350M models. Two key insights emerge:
\begin{enumerate}
    \item On the baseline scalar Rocket core, \texttt{vec\_dot\_f16} consumes a substantially larger fraction of execution time than on the host ($78.03\%$ vs.\ $16.79\%$ at 75M; $41.71\%$ vs.\ $5.22\%$ at 350M) as Rocket lacks hardware FP16 support, making half-precision dot products relatively more expensive. Nevertheless, just as on the host, the share of \texttt{vec\_dot\_i2\_i8\_s} grows rapidly with model size (from $20.63\%$ at 75M to $55.47\%$ at 350M).
    \item Enabling our FU practically eliminates the quantized kernel (\texttt{vec\_dot\_i2\_i8\_s}) as a bottleneck: its execution share collapses from $20.63\%$ down to $1.25\%$ on 75M, and from $55.47\%$ down to $4.40\%$ on 350M. Consequently, over $91\%$ of the remaining runtime on Rocket with our FU is spent in the unquantized \texttt{vec\_dot\_f16} operations.
\end{enumerate}

By Amdahl's Law, Table~\ref{tab:flamegraphs_rocket} quantitatively explains why full-application speedup rises steeply with model size: as models scale past 350M toward 1B parameters, the unaccelerated \texttt{vec\_dot\_f16} fraction continues to shrink (following the trend in Table~\ref{tab:flamegraphs_host}), allowing our $>10\times$ ternary kernel acceleration to translate into progressively larger end-to-end gains.

\subsubsection{End-to-End Speedup and Throughput on Genesys~2}
To evaluate larger models up to 1B parameters and multi-threaded execution, we deployed a quad-core Rocket SoC on a Digilent Genesys~2 FPGA board (equipped with 1~GB of DDR3 memory, overcoming the 512~MB DDR limit of the Nexys Video). Because the Genesys~2 platform targets larger workloads, the 50M and 75M models were omitted to focus experimental time on five representative sizes:125M, 200M, 350M, 700M, and 1B parameters, evaluated with 1 to 4 threads.

\begin{figure*}[t]
    \centering
    \includegraphics[width=1.0\linewidth]{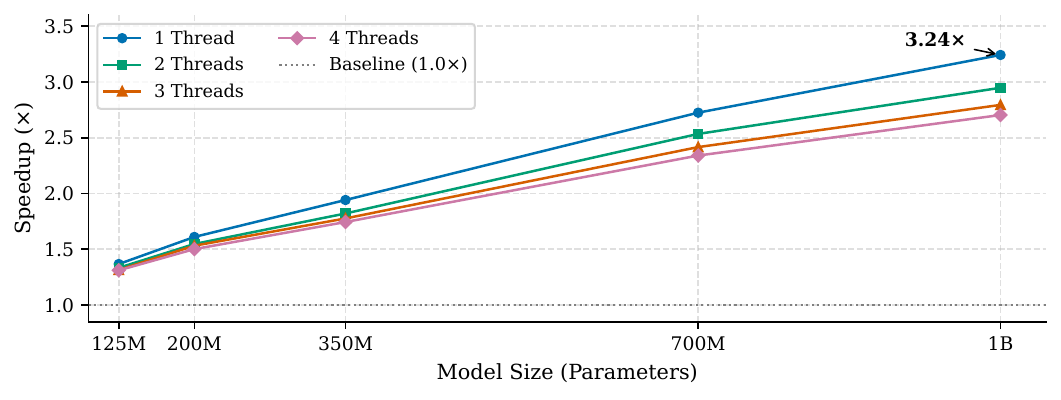}
    \caption{Full-application speedup of \texttt{llama-cli} on a quad-core Rocket with our FU (Digilent Genesys~2) relative to the baseline Rocket across BitNet model sizes (125M--1B) and thread counts (1--4).}
    \label{fig:speedup}
\end{figure*}

Fig.~\ref{fig:speedup} shows the end-to-end speedup achieved by adding our FU to the quad-core Rocket across model sizes and thread counts. Consistent with our profiling analysis, speedup increases with model size at every thread count tested. With a single thread, speedup climbs from $1.37\times$ (125M) to $3.24\times$ on the 1B model. Across four threads, speedup similarly increases from $1.31\times$ (125M) to $2.70\times$ (1B), with no sign of plateauing.

The speedup from the FU decreases as the thread count increases. For the 1B model, it falls from $3.24\times$ at 1~thread to $2.95\times$, $2.79\times$, and $2.70\times$ at 2, 3, and 4~threads, respectively. We hypothesize that, by reducing the time spent on computation in the quantized layers, the FU makes performance more sensitive to contention for shared memory bandwidth as more threads run concurrently.  Additionally, the work in the quantized layers of the evaluated models could be too finely partitioned to be distributed efficiently across threads.

\begin{figure}[t]
    \centering
    \includegraphics[width=1.0\linewidth]{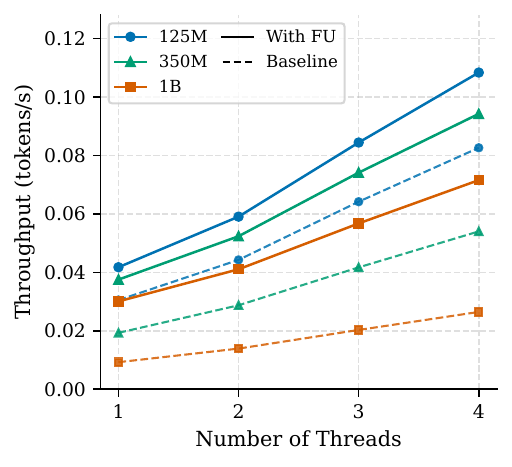}
    \caption{Token-generation throughput (tokens/s) of \texttt{llama-cli} on Genesys~2 across 1--4 threads for 125M, 350M, and 1B BitNet models, comparing Rocket with our FU (solid) against the baseline Rocket (dashed).}
    \label{fig:throughput}
\end{figure}

Fig.~\ref{fig:throughput} reports absolute inference throughput (in tokens/s) across 1 to 4 threads for the 125M, 350M, and 1B models, comparing the FU-augmented Rocket (solid lines) against the baseline Rocket (dashed lines). Throughput scales steadily with thread count for all configurations. For example, on the 1B model with our FU, throughput increases from $0.030$~tokens/s (1~thread) to $0.072$~tokens/s (4~threads), compared to $0.009$~tokens/s to $0.027$~tokens/s on the baseline. Two practical takeaways stand out:
\begin{itemize}
    \item On the 1B model, a \emph{single} Rocket core with our FU ($0.030$~tokens/s) outperforms \emph{four} baseline Rocket cores ($0.027$~tokens/s).
    \item Across all thread counts, the 1B model running with our FU ($0.030$--$0.072$~tokens/s) achieves higher throughput than the 350M baseline ($0.019$--$0.054$~tokens/s) and approaches the 125M baseline ($0.031$--$0.083$~tokens/s), enabling substantially larger models within a comparable latency budget.
\end{itemize}

\section{Conclusion and Future Work}

We have demonstrated that integrating a simple, dedicated ternary SIMD Functional Unit directly into a general-purpose in-order RISC-V processor yields substantial performance improvements for ternary LLM inference at minimal hardware cost. Implemented in Chisel and integrated into the Rocket core via a custom R4-type instruction, our FU incurs only a $1.25\%$ LUT and $0.22\%$ FF increase (and zero additional BRAMs or DSPs) on a single-core Rocket FPGA prototype.

At the kernel level (\texttt{ggml\_vec\_dot\_i2\_i8\_s}), operating natively on packed 2-bit ternary weights achieves a $10.58\times$ cycle speedup over a scalar implementation, delivering more than $3\times$ the kernel performance of the largest evaluated Saturn RISC-V vector unit (\texttt{VLEN=256, DLEN=128}) at less than one-third of its LUT footprint. In full-application \texttt{llama-cli} evaluations running Debian Linux on a quad-core Genesys~2 FPGA prototype, our FU achieves up to a $3.24\times$ speedup on a 1B-parameter BitNet model with one thread ($2.70\times$ with four threads), enabling a single FU-equipped core to surpass four baseline cores on the 1B workload. Function-level profiling reveals that our FU shrinks quantized dot-product execution time to less than $5\%$ of the whole application execution time (on a 350M model), leaving unquantized FP16 layers as the dominant remaining bottleneck and confirming that even higher speedups are expected as model sizes scale further.

As future work, we plan to perform detailed power and energy estimations to quantify the efficiency advantages of lightweight specialized functional units targeting extreme low-bit quantization, as well as to investigate memory-bandwidth behavior under multi-threaded execution and potential acceleration of the remaining unquantized FP16 operations.


\section*{Acknowledgments}

This work was supported by Proyecto PID2022-139664NB-I00 financiado por MCIN/AEI/\allowbreak 10.13039/\allowbreak 501100011033/ FEDER, UE.

\balance
{\sloppy
\bibliographystyle{unsrtnat}
\bibliography{bibliography}
}

\end{document}